\documentclass[aps,prx,reprint,superscriptaddress,amsmath,amssymb,floatfix,nofootinbib]{revtex4-2}

\usepackage[utf8]{inputenc}
\usepackage[T1]{fontenc}
\usepackage{amsmath,amssymb,amsthm,bm}
\usepackage{graphicx}
\usepackage{booktabs}
\usepackage{xcolor}
\usepackage[colorlinks=true,linkcolor=blue!55!black,citecolor=blue!55!black,urlcolor=blue!55!black]{hyperref}

\newcommand{\tmax}{\tau_{\max}}
\newcommand{\wmax}{\omega_{\max}}
\newcommand{\Wacc}{W_{\rm acc}}
\newcommand{\dw}{\delta\omega}
\newcommand{\wres}{\omega_{\rm res}}
\newcommand{\Sk}{\mathcal{S}}
\newcommand{\tcov}{\tau_{\rm cov}}

\newcommand{\Hdiag}{\tilde H_{\rm diag}}
\newcommand{\Hoff}{\tilde H_{\rm off}}
\newcommand{\nmse}{\mathrm{NMSE}}

\newcommand{\rank}{\operatorname{rank}}

\begin{document}

\title{Dynamical readout enrichment for quantum reservoir computing}

\author{Roland Weiszm\"uller}
\email{weiszmuller.roland@ttk.elte.hu}
\affiliation{Department of Physics of Complex Systems, E\"otv\"os Lor\'and University, Egyetem t\'er 1-3, H-1053 Budapest, Hungary}
\affiliation{MTA-ELTE Lend\"ulet ``Momentum'' NewQubit Research Group, P\'azm\'any P\'eter S\'et\'any 1/A, 1117 Budapest, Hungary}

\author{Oscar Bulancea-Lindvall}
\affiliation{Department of Physics of Complex Systems, E\"otv\"os Lor\'and University, Egyetem t\'er 1-3, H-1053 Budapest, Hungary}
\affiliation{MTA-ELTE Lend\"ulet ``Momentum'' NewQubit Research Group, P\'azm\'any P\'eter S\'et\'any 1/A, 1117 Budapest, Hungary}
\affiliation{Department of Physics, Chemistry and Biology, Link\"oping University, 58183 Link\"oping, Sweden}

\author{Alexander G. Balanov}
\affiliation{Department of Physics, Loughborough University, Loughborough LE11 3TU, United Kingdom}

\author{Alexandre Zagoskin}
\affiliation{Department of Physics, Loughborough University, Loughborough LE11 3TU, United Kingdom}

\author{Viktor Iv\'ady}
\email{ivady.viktor@ttk.elte.hu}
\affiliation{Department of Physics of Complex Systems, E\"otv\"os Lor\'and University, Egyetem t\'er 1-3, H-1053 Budapest, Hungary}
\affiliation{MTA-ELTE Lend\"ulet ``Momentum'' NewQubit Research Group, P\'azm\'any P\'eter S\'et\'any 1/A, 1117 Budapest, Hungary}

\author{Gerard McCaul}
\email{eigen@gmccaul.co.uk}
\affiliation{EigenEngine Ltd., 17 King Edwards Road, Ruislip, London, United Kingdom}

\date{\today}

\begin{abstract}
Quantum reservoir computing uses the natural dynamics of a quantum system as a computational resource. The input is encoded in the Hamiltonian, the system evolves, and a simple linear model is trained on measured expectation values. Which tasks such a reservoir can learn is usually explored by numerical trial and error. Here we show that, for a widely used readout in which a single coherent evolution is sampled at many times, the answer can be read off from the Hamiltonian. For a driven qubit, every sampled expectation value is a cosine or a sine of the input at a frequency set by the readout time, so the reservoir behaves like a Fourier synthesiser whose lines are set by the readout times. Its lines form a comb, and a target function can be learned to the extent that its harmonics fall on this comb. Two simple design rules follow. The evolution time must be long enough for the comb to reach the highest harmonic of the target, and the number of readout times must be large enough to resolve the harmonics. For coupled qubits, the Hellmann-Feynman theorem bounds how fast the comb grows with the evolution time, and an exact selection rule shows that interactions commuting with the input drive, such as the Heisenberg coupling, add no new lines at any strength. Anisotropic couplings, in contrast, lower the error by about four orders of magnitude, and every added qubit can shorten the required evolution time, at best in inverse proportion to the number of qubits. Simulations of one to five qubits confirm these predictions.
\end{abstract}

\maketitle

\newpage

\section{Introduction}
\label{sec:intro}

Reservoir computing uses the dynamics of a fixed, high-dimensional system as a feature map and trains only a linear readout layer. The framework emerged from echo-state networks \cite{jaeger_echo_2001} and liquid-state machines \cite{maass_real-time_2002}, which were later unified into a common account of reservoir training \cite{verstraeten_experimental_2007,lukosevicius_reservoir_2009}. Since the readout is the only trained object, the approach combines the expressive power of a nonlinear dynamical system with the training cost of linear regression, and no gradient has to be propagated through the dynamics. Echo-state networks with fading memory are universal approximators of a broad class of input-output maps \cite{grigoryeva_echo_2018,gonon_fading_2021}. Because the reservoir itself is never trained, it need not be a simulated network, and physical reservoir computing has been realised in electronic, photonic, spintronic, mechanical and many other substrates \cite{tanaka_recent_2019,nakajima_reservoir_2021}.

An important step towards compact physical reservoirs was the virtual-node construction of Appeltant et al.~\cite{appeltant_information_2011}, in which a single nonlinear element in a delayed feedback loop, sampled at many points within one delay interval, replaces an entire network of coupled units. This time-multiplexed scheme was soon implemented in optoelectronic \cite{larger_photonic_2012} and all-optical \cite{brunner_parallel_2013} hardware, and photonic reservoir computing has since become a field of its own \cite{vandersande_advances_2017}. The capacity of such reservoirs is usually characterised by two complementary concepts. Random-feature arguments describe what a fixed nonlinear map contributes to a linear readout \cite{rahimi_random_2007}, and the information processing capacity quantifies which functions of the input history a reservoir can reconstruct \cite{dambre2012information}.

Quantum reservoir computing applies the same idea to quantum systems, whose large Hilbert space and rich dynamics can provide an expressive feature map that is accessed through a small number of measured observables \cite{fujii2017harnessing,mujal_opportunities_2021}. Fujii and Nakajima introduced the scheme with disordered spin ensembles and already used temporal multiplexing, i.e., the readout of the same observables at several instants of the evolution, to increase the number of features \cite{fujii2017harnessing}. Spatial multiplexing of several quantum reservoirs was later shown to enhance the computational power further \cite{nakajima_boosting_2019}. Quantum reservoirs have been proposed and demonstrated on a wide range of platforms, including networks of coupled quantum nodes that process quantum states \cite{ghosh2019quantum}, noisy superconducting quantum processors \cite{chen_temporal_2020}, a single nonlinear oscillator \cite{govia_quantum_2021}, and large analog neutral-atom arrays \cite{kornjaca_large-scale_2024}. Their performance depends on the dynamical regime of the reservoir \cite{martinez-pena_dynamical_2021}, on the nonlinearity of the input encoding \cite{govia_nonlinear_2022,innocenti_potential_2023}, on the memory provided by the dynamics or by measurement feedback \cite{kobayashi_feedback_2024}, and on the statistical noise of a finite number of measurements \cite{hu_tackling_2023}. The information processing capacity of spin-based quantum reservoirs has also been mapped in detail \cite{martinez-pena_information_2023}.

A complementary line of work concerns the function classes of quantum models. For parametrised circuits in which the data enter through Hamiltonian encoding gates, the model output is a trigonometric polynomial in the input, whose frequencies are the eigenvalue gaps of the encoding generator \cite{schuld_effect_2021,perez-salinas_data_2020,gilvidal_input_2020}. This Fourier perspective has been used to characterise the expressivity of such circuits and their gradients \cite{wierichs_general_2022,nemkov_fourier_2023,casas_multidimensional_2023}, and a related spectral view has recently been applied to photonic reservoirs \cite{mccaul_unwrapping_2025}.

Despite this progress, the design of a temporally multiplexed quantum reservoir remains largely empirical. Such a reservoir is specified by the evolution window over which its dynamics is sampled, the set of readout times, the interaction, and the number of qubits. In practice these quantities are fixed by parameter scans, and the benefit of an additional qubit is established by simulating both configurations. The minimal quantum reservoir of McCaul et al.~\cite{mccaul2025minimal} shows that the readout deserves particular attention. Its dynamics at any instant depends on a single input value, so the reservoir carries no memory, and yet the scheme performs well on regression and prediction tasks. A substantial part of its computational power must therefore originate in the construction of the readout vector. This raises the question of whether the Hamiltonian and the target function together determine, before any simulation, the class of functions that a sampled quantum reservoir can represent.

\begin{figure*}[tb]
\centering
\includegraphics[width=0.9\textwidth]{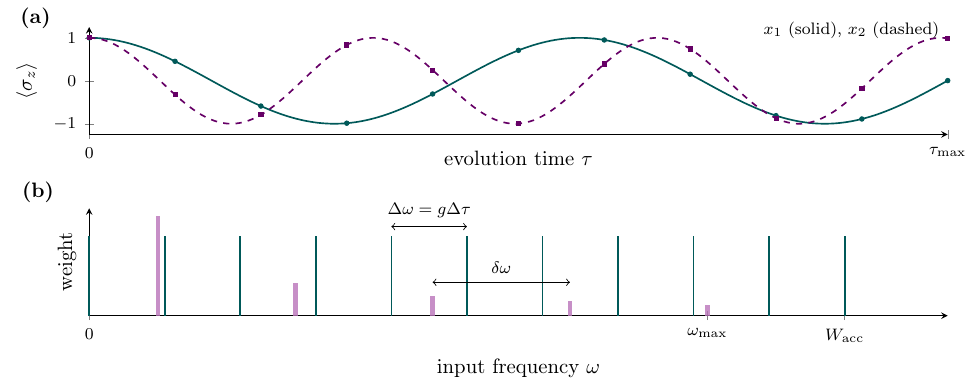}
\caption{Schematic of the construction; the curves are illustrative and not simulation data. (a)~One coherent trajectory per input, shown for two inputs $x_1$ (solid line, circles) and $x_2$ (dashed line, squares), sampled at $K$ readout times $\tau_k\in[0,\tmax]$ (markers). For a single qubit $\langle\sigma_z\rangle=\cos(2u\tau)$ with drive $u=\xi+\beta x$, so the sample at $\tau_k$ is a cosine of the input $x$ with frequency $2\beta\tau_k$. (b)~The readout therefore supplies a comb of lines at $\omega_k=g\tau_k$ in input frequency (thin lines), ending at $\Wacc=g\tmax$, with $g=2\beta$ for one qubit and $g\le 2M\beta$ for $M$ qubits. A target with harmonics up to $\wmax$ (thick bars, here odd harmonics with spacing $\dw$) is representable when the comb reaches it, $\Wacc\ge\wmax$ (coverage, C1), and when its spacing $\Delta\omega$ resolves the harmonics (resolution, C2).}
\label{fig:schematic}
\end{figure*}

In this paper we address this question for the simplest form of the construction, a single coherent evolution sampled at $K$ times in a window $[0,\tmax]$. We view the sampled reservoir as a spectrometer operated in reverse, whose spectral lines are placed by the readout times, Fig.~\ref{fig:schematic}. Section~\ref{sec:framework} formulates the learning problem as a projection onto the space spanned by the sampled readout functions. In Sec.~\ref{sec:single} we derive these functions exactly for a single driven qubit, test the resulting picture on sinusoidal and square-wave targets and on irregular readout times, and derive conditions on the evolution window and on the number of readout times. In Sec.~\ref{sec:two} we analyse how an interaction between two qubits changes the spectrum available to the readout, derive a bound on the dispersion of the transition frequencies and a selection rule for the interaction, and compare isotropic and anisotropic couplings at a fixed readout budget. Section~\ref{sec:many} extends the analysis to registers of up to five qubits, and Sec.~\ref{sec:discussion} summarises the resulting design relations and their limitations. Proofs and numerical conventions are collected in Appendices~\ref{app:proofs} and \ref{app:numerics}.

\section{Framework}
\label{sec:framework}

This section defines the learning problem, the encoding and the readout, and it proves the statement on which every later result rests, namely that the attainable accuracy is a property of the space spanned by the readout functions. Throughout this article, we set $\hbar=1$ and express energies in units of a reference energy $E_0$ and times in units of $\hbar/E_0$.

\subsection{Learning problem and linear readout}
\label{sec:learning}

A reservoir computer approximates a map from inputs to outputs. We restrict attention to the memoryless case, in which the target is a function $y=f(x)$ of a scalar input $x$. The training set consists of $N$ inputs $x_n$ on an interval $[0,L_x]$ and the corresponding targets $y_n=f(x_n)$, collected in the row vector $y\in\mathbb{R}^N$. For each input the reservoir returns a real readout vector $\vec r(x_n)\in\mathbb{R}^{F}$, and the $N$ readout vectors are the columns of the readout matrix $R\in\mathbb{R}^{F\times N}$. A row vector of trained weights $w\in\mathbb{R}^{F}$ maps the readout matrix linearly onto the reservoir output,
\begin{equation}
\label{eq:linearmap}
\bar y = w\,R.
\end{equation}
 The weights minimise the squared error under a Tikhonov penalty \cite{hoerl1970ridge},
\begin{align}
\label{eq:ridgeobj}
w &= \operatorname*{arg\,min}_{w'}\left[\lVert y-w'R\rVert_2^2+\lambda\lVert w'\rVert_2^2\right] \nonumber\\
 &= y R^{T}\left(RR^{T}+\lambda I\right)^{-1}.
\end{align}
Accuracy is quantified by the normalised mean squared error
\begin{equation}
\label{eq:nmse}
\nmse = \frac{\lVert y-\bar y\rVert_2^2}{N\,{\rm Var}(y)}.
\end{equation}
Any reported held-out error is evaluated on a separate dataset that does not overlap with the training inputs from Eq.~(\ref{eq:ridgeobj}).

Two consequences of this construction are used throughout the paper. First, $w$ is the only trained object, and no gradient reaches the reservoir. Second, Eq.~(\ref{eq:ridgeobj}) has a closed form, so the attainable accuracy can be analysed directly from $R$. To see this, we regard every function sampled at the $N$ training inputs as a vector in $\mathbb{R}^N$. The target is such a vector, $y$, and so is each of the $F$ readout functions, i.e., each row of $R$. Since $\bar y=wR$, the reservoir output is a linear combination of these rows, and for any choice of weights it lies in their span, the row space $\Sk\subset\mathbb{R}^N$ of $R$. Let $P$ and $P^\perp=1-P$ be the orthogonal projectors onto $\Sk$ and onto its complement. The target then decomposes as $y=Py+P^\perp y$, and for every $\bar y\in\Sk$ the residual satisfies $\lVert y-\bar y\rVert_2^2=\lVert Py-\bar y\rVert_2^2+\lVert P^\perp y\rVert_2^2\ge\lVert P^\perp y\rVert_2^2$. Hence
\begin{equation}
\label{eq:floor}
\nmse \ge \nmse_{\min} = \frac{\lVert P^\perp y\rVert_2^2}{N\,{\rm Var}(y)}.
\end{equation}
The bound is attained by the unpenalised least squares solution, $\bar y=Py$, which Eq.~(\ref{eq:ridgeobj}) approaches as $\lambda\to0$. For $\lambda>0$ ridge regression still returns an output in $\Sk$, but one that is shrunk towards zero and therefore lies farther from $y$, so regularisation cannot bring the in-sample error below $\nmse_{\min}$. When an unpenalised constant is included in the regression, the constant vector is part of $\Sk$ and the argument is unchanged. Equation~(\ref{eq:floor}) depends on the target and on the readout functions, but not on the weights. The component of the target orthogonal to $\Sk$ cannot be recovered by any training. A reservoir can therefore learn a target only to the extent that the target lies in $\Sk$, and the subspace spanned by the readout functions determines what the reservoir can learn. The rest of the paper is devoted to determining $\Sk$ from the Hamiltonian.

\subsection{Hamiltonian encoding}
\label{sec:encoding_def}

In our model, the input enters a reservoir of $M$ qubits through an affine map onto the local drive amplitudes,
\begin{equation}
\label{eq:ui}
u^{m}(x) = \xi^{m} + \beta^{m} x, \qquad m=1,\dots,M,
\end{equation}
and the Hamiltonian is
\begin{equation}
\label{eq:hm}
H(x) = \sum_{m=1}^{M} u^{m}(x)\,\sigma_x^{(m)} + H_{\rm int},
\end{equation}
where $\sigma_x^{(m)}$ is the Pauli $x$ operator of qubit $m$ and $H_{\rm int}$ is an input-independent interaction. For $M=1$ we write $u=\xi+\beta x$. The two coefficients of Eq.~(\ref{eq:ui}) play different roles, and the distinction is used repeatedly. The offset $\xi^m$, which we call the detuning, sets the drive at zero input, and hence a baseline precession rate, but not how the drive varies with the data. The scale $\beta^m$ is the input sensitivity, it sets the rate at which the drive and every transition frequency moves as the input varies.

\subsection{Temporally multiplexed readout}
\label{sec:readout_def}

The reservoir starts from a fixed product state $|\Psi_0\rangle=|{\uparrow_z}\rangle^{\otimes M}$ and evolves under $H(x)$. The measured quantities are expectation values of local Pauli operators $\sigma_\mu^{(m)}$, $\mu\in\{x,y,z\}$, of qubit $m$,
\begin{equation}
\label{eq:obs}
O_\mu^{(m)}(x,\tau) = \langle\Psi_0|\,e^{iH(x)\tau}\,\sigma_\mu^{(m)}\,e^{-iH(x)\tau}\,|\Psi_0\rangle,
\end{equation}
sampled at $K$ readout times $\tau_k\in[0,\tmax]$. Unless stated otherwise the times form the uniform grid: $\tau_k=(k-1)\Delta\tau$ with $\Delta\tau=\tmax/(K-1)$. We measure $\sigma_y^{(m)}$ and $\sigma_z^{(m)}$ on every qubit, so the readout vector of input $x_n$ is
\begin{equation}
\label{eq:augmented}
\vec r(x_n) = \bigoplus_{m=1}^{M}\bigoplus_{k=1}^{K}\left[O_y^{(m)}(x_n,\tau_k)\oplus O_z^{(m)}(x_n,\tau_k)\right],
\end{equation}
 and the dimension $F$ of the readout (feature) vector introduced in Sec.~\ref{sec:learning} becomes
\begin{equation}
\label{eq:budget}
F = 2MK.
\end{equation}
We call $F$ the readout budget, since it counts the expectation values that must be measured per input. Comparisons between reservoirs of different size are always made at equal $F$. In an experiment, each of these expectation values is estimated from repeated runs of the protocol. For a given input $x_n$ and readout time $\tau_k$, the register is prepared in $|\Psi_0\rangle$, evolved for the time $\tau_k$ and measured projectively, which destroys the state. Since $\sigma_y^{(m)}$ and $\sigma_z^{(m)}$ do not commute, they require separate runs, whereas the same Pauli operator can be measured on all qubits in one run. Every pair $(x_n,\tau_k)$ therefore requires two sets of $N_{\rm s}$ runs, i.e., $2KN_{\rm s}$ runs per input, and the statistical error of each estimated expectation value scales as $1/\sqrt{N_{\rm s}}$. Throughout this work we treat the expectation values as exact and discuss the consequences of a finite $N_{\rm s}$ in Sec.~\ref{sec:discussion}.

The readout vector defined in Eq.~(\ref{eq:augmented}) depends on the present input only, which is the memoryless setting of Ref.~\cite{mccaul2025minimal}. Memory can be restored by delay embedding, which appends the readout vectors of previous inputs \cite{mccaul2025minimal,takens1981detecting}. \emph{Delay embedding is not used here}, so every statement below concerns the function space spanned by the sampled readout functions alone.
\section{The single-qubit reservoir}
\label{sec:single}

We first ask what the smallest possible reservoir, i.e.\ one driven qubit, can represent. The case is exactly solvable, and every design relation of the paper can be derived for it in closed form before being extended to interacting systems in Secs.~\ref{sec:two} and \ref{sec:many}.

\subsection{Exact Fourier structure of the readout}
\label{sec:fourier}

For $M=1$ and $H_{\rm int}=0$, Eq.~(\ref{eq:hm}) reads $H(x)=u(x)\,\sigma_x$ with $u=\xi+\beta x$, and the initial state is $|{\uparrow_z}\rangle$. The propagator $e^{-iu\sigma_x\tau}$ rotates the Bloch vector about the $x$ axis by the angle $2u\tau$, so that
\begin{equation}
\label{eq:oyoz}
O_y(x,\tau) = -\sin(2u\tau), \qquad O_z(x,\tau) = \cos(2u\tau).
\end{equation}
These expressions are exact for every drive and every time. For $M=1$ the $F=2K$ rows of the readout matrix $R$ of Sec.~\ref{sec:learning} are therefore the functions $O_y(x,\tau_k)$ and $O_z(x,\tau_k)$, $k=1,\dots,K$, evaluated at the $N$ inputs. Inserting Eq.~(\ref{eq:oyoz}) into Eq.~(\ref{eq:linearmap}) and writing the weights of the two observables as $w_k$ ($\sigma_z$) and $v_k$ ($\sigma_y$) gives the reservoir output
\begin{equation}
\label{eq:comb}
\bar y(x) = \sum_{k=1}^{K}\left[w_k\cos(2u\tau_k) - v_k\sin(2u\tau_k)\right].
\end{equation}
The readout of one driven qubit is thus a finite trigonometric series. Its frequencies are fixed by the readout times and its coefficients are the trained weights. With $u=\xi+\beta x$ each readout time contributes one cosine and one sine of the input with frequency
\begin{equation}
\label{eq:grid}
\omega_k = 2\beta\tau_k, \qquad \Delta\omega = 2\beta\,\Delta\tau,
\end{equation}
where the second relation holds on the uniform grid.
The $K$ readout times are therefore not $K$ generic nonlinear features; they are $K$ lines of a comb whose position and spacing are set by the sampling.

By Eq.~(\ref{eq:floor}), the attainable accuracy is determined by how much of the target lies in the span $\Sk$ of these $2K$ functions. For a single qubit, $\Sk$ is spanned by cosines and sines of the input at the frequencies $\omega_k=2\beta\tau_k$, which are fixed by the encoding and the readout times. The target can therefore be represented only to the extent that it is composed of these frequencies, and any spectral component of the target that falls outside this set contributes to the error level. The trained weights estimate the coefficients of the target in a finite, nonorthogonal frequency set, which is studied in nonharmonic Fourier analysis.

From the machine-learning side the scheme is a random-feature model \cite{rahimi_random_2007} whose features are generated by Rabi dynamics. From the quantum machine-learning side it is the reservoir counterpart of the result that data-encoded quantum models are trigonometric polynomials whose frequencies are the eigenvalue gaps of the encoding generator \cite{schuld_effect_2021,gilvidal_input_2020,perez-salinas_data_2020,wierichs_general_2022,nemkov_fourier_2023}, and the nonlinearity of the map originates in the encoding \cite{govia_nonlinear_2022,innocenti_potential_2023}. We note that the single-qubit case contains no intrinsically quantum element, since a classical oscillator sampled at the same times defines the same $\Sk$. What the qubit provides is an exactly solvable instrument.

With $u=\xi+\beta x$, the detuning $\xi$ enters the readout functions only through the input-independent phase $2\xi\tau_k$ of each line. This phase rotates the two quadratures of each readout time, i.e. its sine and cosine readout functions $O_y$ and $O_z$, into each other, and, as shown in Appendix~\ref{app:xi}, it leaves the accuracy of the combined readout exactly unchanged. The detuning thus only sets a baseline precession rate, and the representable functions are determined by the input scale $\beta$ and the readout times. For a single quadrature the phase does matter, which is why Sec.~\ref{sec:sinusoid} uses $\xi=0$.

Besides its span, a second property of $R$ controls the size of the weights, and it appears in every later section. On a dense grid neighbouring rows of $R$ differ by $\cos 2u(\tau_k+\Delta\tau)-\cos 2u\tau_k=O(u\Delta\tau)$ and become nearly parallel as $\Delta\tau\to 0$. The smallest singular values $s_i$ of $R$ then approach zero, and the component of $w$ along the corresponding singular direction scales as $s_i/(s_i^2+\lambda)$
. Ridge regression yields large, mutually cancelling weights. Their magnitude reflects the singular spectrum of $R$ and not a failure of the dynamics \cite{cule_ridge_2013,dobriban_high-dimensional_2018}. Supplying both quadratures at every readout time improves the conditioning, since $\cos$ and $\sin$ at the same $\tau_k$ are far from parallel. We test these predictions in Secs.~\ref{sec:sinusoid} to \ref{sec:sampling}.
\label{sec:conditioning}

\begin{figure*}[tb]
\includegraphics[width=\textwidth]{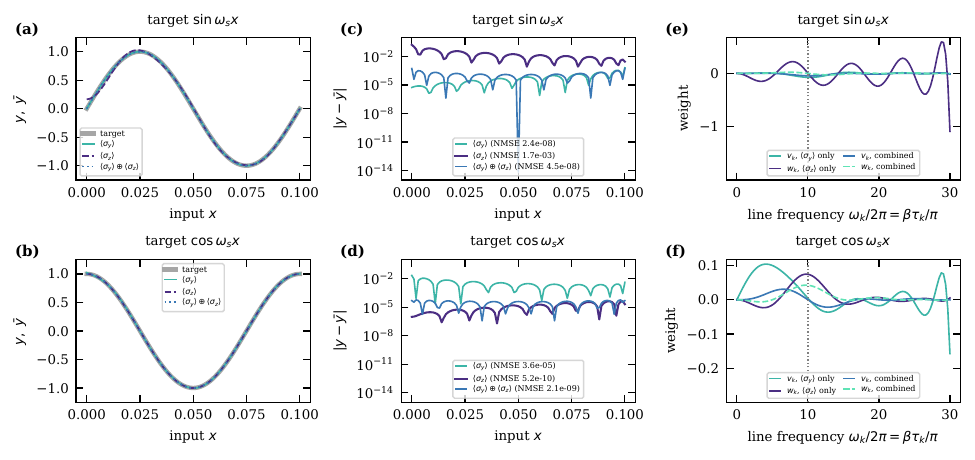}
\caption{Single qubit, sinusoidal targets $\sin(\omega_sx)$ (left) and $\cos(\omega_sx)$ (right) over one period, at $K=100$. (a,b)~Reconstructions from $\langle\sigma_y\rangle$ alone, $\langle\sigma_z\rangle$ alone and the combined readout $\langle\sigma_y\rangle\oplus\langle\sigma_z\rangle$. (c,d)~Pointwise residual $|y-\bar y|$ against the input $x$. The legend gives the NMSE of each readout. (e,f)~Trained weights against the line frequency $\omega_k/2\pi=\beta\tau_k/\pi$ of the readout time $\tau_k$, $v_k$ for $\langle\sigma_y\rangle$ and $w_k$ for $\langle\sigma_z\rangle$, for the single-quadrature readouts and for the combined readout. The dotted line marks the target frequency, $\omega_s/2\pi=10$. Parameters in Table~\ref{tab:params}. }
\label{fig:sinusoid}
\end{figure*}

\subsection{Sinusoidal targets}
\label{sec:sinusoid}

The simplest test of function reconstruction, i.e., of learning a target $y=f(x)$ from the readout, is a single sinusoid, $y=\sin(\omega_s x)$ or $y=\cos(\omega_s x)$ with $\omega_s=20\pi$, i.e., ten periods per unit input, sampled at $N=101$ points over one period, $x\in[0,0.1]$. We use $\xi=0$, $\beta=1$ and $K=100$ readout times on $[0,30\pi]$, so that the comb of Eq.~(\ref{eq:grid}) extends to $60\pi$, well beyond the target frequency. For this choice of parameters one line of the comb, $\omega_{34}=2\beta\tau_{34}$, coincides exactly with $\omega_s$, so that $\sin(\omega_sx)$ and $\cos(\omega_sx)$ are themselves among the readout functions.

Figure~\ref{fig:sinusoid} shows the reconstructions (a,b), the pointwise residuals (c,d) and the trained weights (e,f) for each quadrature alone and for the combined readout. All three readouts reproduce both targets closely, Fig.~\ref{fig:sinusoid}(a,b). The only visible deviation is the reconstruction of $\sin(\omega_sx)$ from $\langle\sigma_z\rangle$, which starts at $\bar y\approx0.15$ instead of zero and is flat at small $x$.

For the matched quadrature the target lies in the span, $P^\perp y=0$, and by Eq.~(\ref{eq:floor}) the attainable error is zero. The remaining errors, $\nmse=2.4\times10^{-8}$ for the sine and $5.2\times10^{-10}$ for the cosine, are therefore caused entirely by the regularisation. The same holds for the combined readout, whose span contains that of the matched quadrature. Its error is nevertheless larger, by a factor of about two for the sine and four for the cosine. Since both readouts would reproduce the target exactly as $\lambda\to0$, this ordering is a consequence of the finite regularisation and not of the span. In both cases the pointwise residual stays below $10^{-3}$, Fig.~\ref{fig:sinusoid}(c,d).

The mismatched quadrature cannot represent the target exactly, and its error is larger by nearly five orders of magnitude, $\nmse=1.7\times10^{-3}$ for the sine and $3.6\times10^{-5}$ for the cosine. Its residual is largest at $x=0$, Fig.~\ref{fig:sinusoid}(c,d), which follows from the parity of the basis. Every linear combination of the cosines $\cos(\omega_kx)$ has a vanishing first derivative at $x=0$, whereas the target $\sin(\omega_sx)$ has the slope $\omega_s$ there. The regression can match the target away from $x=0$ only at the cost of a residual near $x=0$, which appears in Fig.~\ref{fig:sinusoid}(a) as the flat start of the reconstruction. This is a systematic misfit caused by the restricted basis and not overfitting. For the cosine the obstruction appears one order higher in the derivative than for the sine, which is consistent with the smaller error of the mismatched cosine fit.

The weights reflect the same distinction. For the matched quadrature and for the combined readout they remain below about $0.1$ in magnitude, Fig.~\ref{fig:sinusoid}(e,f). Although the comb contains the exact target function at $k=34$, the regression does not concentrate the weight on this line. In Fig.~\ref{fig:sinusoid}(f), for instance, the matched weights $w_k$ form a smooth bump around the target frequency, $\omega_k/2\pi\approx10$, that extends over more than thirty lines. This is the effect of the nearly parallel rows of $R$ discussed in Sec.~\ref{sec:fourier}. The line spacing $\Delta\omega=2\beta\Delta\tau\approx0.6\pi$ is about thirty times smaller than the frequency resolution $2\pi/L_x=20\pi$ of the input interval, so neighbouring readout functions are nearly indistinguishable on $[0,L_x]$, and the penalty $\lambda\lVert w\rVert^2$ is lowered by spreading the weight over them. With the mismatched quadrature, the weights are larger and oscillate with an amplitude that grows towards the end of the window, reaching about $-1.1$ at the last readout time in Fig.~\ref{fig:sinusoid}(e). Large weights of this kind are the signature of the ill-conditioned fit described in Sec.~\ref{sec:fourier}.

\begin{figure}[tb]
\includegraphics[width=\columnwidth]{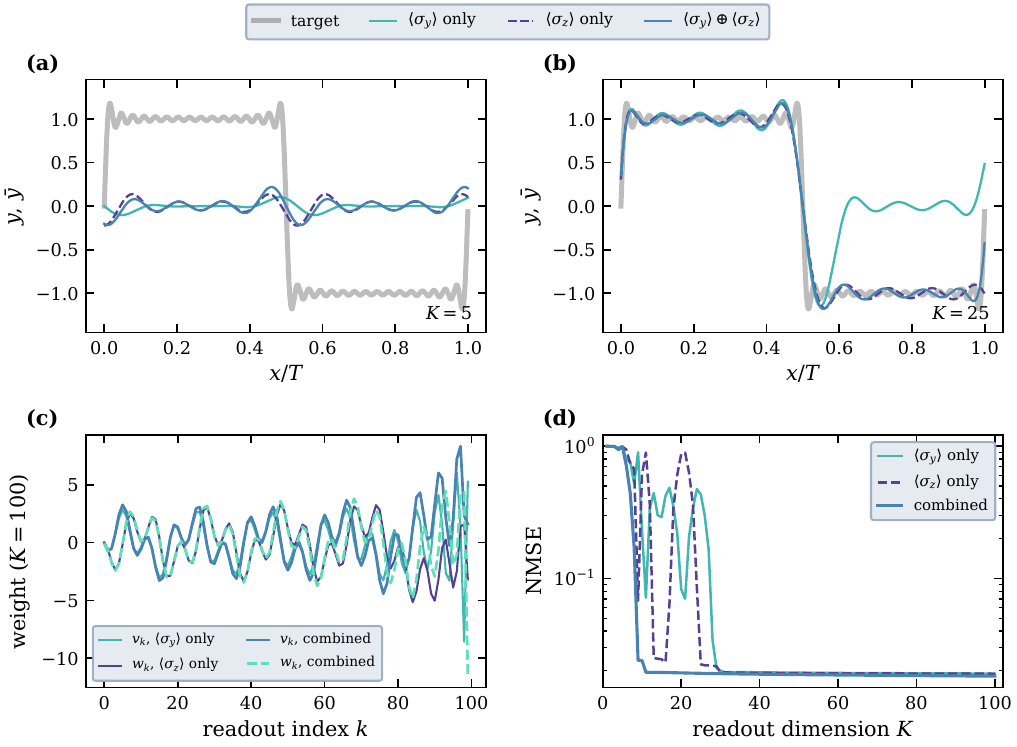}
\caption{Single qubit, truncated square wave over one full period, on a comb that does not reach the spectral reach of the target. (a,b)~Reconstructions at $K=5$ and $K=25$ from $\langle\sigma_y\rangle$ alone, $\langle\sigma_z\rangle$ alone and the combined readout. (c)~Trained weights at $K=100$. (d) NMSE against $K$ for the three readouts. The steep descent ends where the resolution condition of Sec.~\ref{sec:design} is met. The plateau that follows is the power of the harmonics above $\Wacc$ and is removed by a longer window, not by a larger $K$. Parameters of the simulations can be found in Table~\ref{tab:params}. }
\label{fig:nmse_dim}
\end{figure}

\subsection{Truncated square wave}
\label{sec:square}

A sinusoid occupies a single frequency. A more demanding target requires a response across a broad band simultaneously. For this purpose, we use the truncated square wave
\begin{equation}
\label{eq:squarewave}
y(x) = \frac{4}{\pi}\sum_{l=0}^{L-1}\frac{1}{2l+1}\sin\!\left(\frac{2\pi(2l+1)}{T_{\rm p}}\,x\right), \qquad L=16.
\end{equation}
Two numbers characterise the spectrum of the target, the highest harmonic, which we call the spectral reach,
\begin{equation}
\label{eq:omegamax}
\wmax = \frac{2\pi(2L-1)}{T_{\rm p}},
\end{equation}
and the spacing of consecutive harmonics,
\begin{equation}
\label{eq:domega}
\dw = \frac{4\pi}{T_{\rm p}}.
\end{equation}
In most of the paper we use $T_{\rm p}=4\pi$, for which $\wmax=15.5$ and $\dw=1$. The example of this subsection uses $T_{\rm p}=2\pi$, for which the harmonics lie at $\omega=1,3,\dots,31$, so that $\wmax=31$ and $\dw=2$. The target is sampled over one full period, $x\in[0,2\pi]$.

The readout supplies lines at $\omega_k=2\beta\tau_k$ between zero and the highest line $\Wacc=2\beta\tmax$. For the parameters of Fig.~\ref{fig:nmse_dim}, $\beta=0.2$ and $\tmax=6\pi$, the highest line lies at $\Wacc\approx7.5$. The comb therefore covers only the four lowest harmonics, $\omega=1,3,5,7$, and the twelve higher ones lie above it. The number of readout times $K$ does not change this range. It only sets how densely the range is filled, with the line spacing $\Delta\omega=\Wacc/(K-1)$.

Figure~\ref{fig:nmse_dim} shows how the accuracy develops with $K$. At $K=5$, the lines are apart and none of the readouts reproduces the target, see Fig.~\ref{fig:nmse_dim}(a). At $K=25$ the reconstruction reproduces the steps of the square wave but not their sharp edges and the fine ripple, see Fig.~\ref{fig:nmse_dim}(b). The error of the combined readout drops steeply between $K=7$ and $K=9$, Fig.~\ref{fig:nmse_dim}(d). At $K=9$ the line spacing is $\Delta\omega\approx0.94$. This is just below the frequency resolution $2\pi/L_x=1$ of the input interval, the smallest separation at which two frequencies can be distinguished on an interval of length $L_x=2\pi$. Once the spacing reaches this resolution, every harmonic below $\Wacc$ has a line close enough to be represented, and further lines add no new frequencies within the covered range. To reproduce the sharp edges and the fine ripple at $K=25$, see Fig.~\ref{fig:nmse_dim}(b), harmonics above $\Wacc$ are needed.

Beyond $K\approx9$ the error of the combined readout stays on a plateau, $\nmse\approx0.02$, which decreases only marginally up to $K=100$. By Eq.~(\ref{eq:floor}) this plateau is set by the part of the target that lies outside the span, i.e., by the harmonics above $\Wacc$. These harmonics carry about $4\%$ of the power of the target, which is of the same order as the plateau. Since adding readout times only fills the range $[0,\Wacc]$ more densely, the plateau cannot be removed by increasing $K$. It can be removed only by moving $\Wacc$ above $\wmax$, i.e., by a longer window or a larger input scale.

The trained weights at $K=100$ are of order one and grow to about ten at the latest readout times, see Fig.~\ref{fig:nmse_dim}(c), although the target amplitude is one. At this $K$ the line spacing is about $0.08$, more than ten times finer than the resolution of the input interval. Many neighbouring rows of $R$ are then nearly parallel, and the regression builds the target from large, partially cancelling weights, as discussed in Sec.~\ref{sec:fourier}.

The single quadratures behave less regularly than the combined readout. Their errors fall at similar $K$, but at several values of $K$ up to about $30$ they return close to order unity, Fig.~\ref{fig:nmse_dim}(d). An example is the $\langle\sigma_y\rangle$ reconstruction at $K=25$, which fails in the second half of the period, Fig.~\ref{fig:nmse_dim}(b). Above $K\approx30$ all three readouts share the same plateau.

The two observations of this subsection, that the highest line $\Wacc$ limits which harmonics can be represented and that the line spacing must reach the resolution of the input interval, are turned into general design conditions in Sec.~\ref{sec:design}.

\begin{figure*}[tb]
\includegraphics[width=0.8\textwidth]{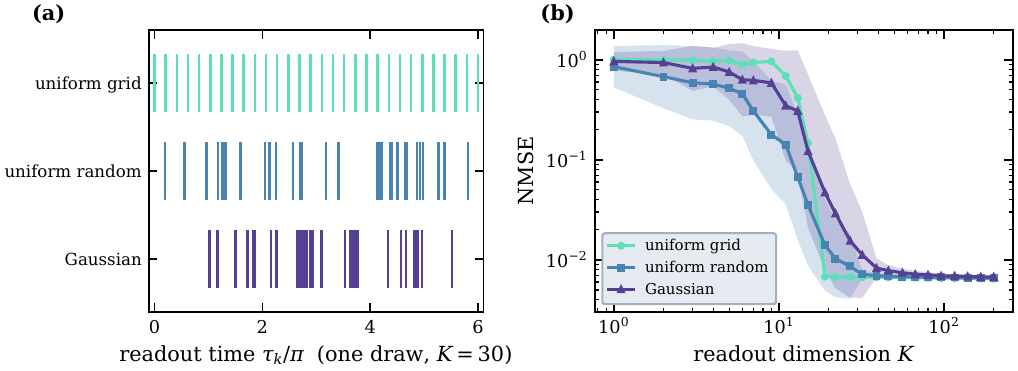}
\caption{Dependence on the readout time scheme, for the square wave of Eq.~(\ref{eq:squarewave}) with $T_{\rm p}=4\pi$ over one full period. (a)~One draw of $K=30$ readout times, in units of $\pi$, for the uniform grid, uniform random times and truncated Gaussian times (mean $\tmax/2$, standard deviation $\tmax/4$). (b)~NMSE against $K$. For the random schemes the line is the geometric mean over $100$ independent draws of $\{\tau_k\}$, and the band spans one standard deviation of $\log\nmse$. All three schemes converge to the plateau set by the harmonics above $\Wacc\approx7.5$. Parameters can be found in Table~\ref{tab:params}.}
\label{fig:sampling}
\end{figure*}

\subsection{Sampling scheme and robustness}
\label{sec:sampling}

So far the readout times formed a uniform grid. Equation~(\ref{eq:comb}) holds for any set of readout times, however, and a different set only changes the frequencies $\omega_k=2\beta\tau_k$ of the lines. Here we ask how much the accuracy depends on the regularity of the grid. The question is also of practical relevance, since an experimental readout does not sample the evolution at exactly prescribed times.

We compare three sampling schemes on the same window $[0,\tmax]$, the uniform grid, random times drawn from a uniform distribution, and random times drawn from a Gaussian distribution centred at $\tmax/2$ with standard deviation $\tmax/4$, truncated to the window. Figure~\ref{fig:sampling}(a) shows one draw of each scheme at $K=30$. The Gaussian scheme concentrates the readout times in the middle of the window and leaves both of its ends sparsely sampled, i.e., it places few lines at low and at high frequencies. For the random schemes the error at a given $K$ is itself a random variable, and Fig.~\ref{fig:sampling}(b) shows its geometric mean and spread over $100$ independent draws.

The target is the square wave of Eq.~(\ref{eq:squarewave}) with $T_{\rm p}=4\pi$, sampled over one full period. Its harmonics lie at $\omega=0.5,1.5,\dots,15.5$, and the fundamental at $\omega=0.5$ alone carries about $80\%$ of its power. With $\beta=0.2$ and $\tmax=6\pi$ the comb ends at $\Wacc=2\beta\tmax\approx7.5$ for every sampling scheme, so it covers the eight lowest harmonics. The frequency resolution of the input interval is $2\pi/L_x=0.5$.

At large $K$ the three schemes give the same error, Fig.~\ref{fig:sampling}(b). They converge to a common plateau, $\nmse\approx7\times10^{-3}$, which is set by the harmonics above $\Wacc$, as in Sec.~\ref{sec:square}. These carry about $1\%$ of the power of the target. Since the sampling scheme does not change $\Wacc$, it cannot change this plateau either.

The schemes differ in how fast they approach the plateau. The error of the uniform grid stays close to unity up to $K\approx9$, falls steeply between $K\approx10$ and $K\approx16$, and reaches the plateau at $K\approx18$. Random times behave differently. Below $K\approx15$ both random schemes give a lower error than the grid, and uniform random times are the most accurate. Already at small $K$ some random times fall close to zero, and the corresponding lines lie near the fundamental. Above $K\approx16$ the ordering is reversed. Both random schemes approach the plateau more slowly than the grid, since their irregular spacing leaves some harmonics below $\Wacc$ without a nearby line until $K$ is large. The Gaussian scheme is the slowest, with an error several times above the grid at $K\approx20$ to $30$, and it joins the plateau only at $K\approx50$ to $100$. This is consistent with its sparse sampling of the ends of the window, which contain the lines near the fundamental and near $\Wacc$. The spread over draws is largest for the Gaussian scheme.

These results show that the regularity of the grid is not essential. Any set of $K$ distinct readout times defines an admissible basis, Eq.~(\ref{eq:comb}), and the sampling scheme affects the accuracy only through which frequencies happen to be covered at a given $K$ and through the conditioning of $R$. Once the lines are dense over the whole interval $[0,\Wacc]$, every scheme reaches the same accuracy. The comparison also tests the robustness of the scheme against timing imprecision, of which fully random readout times are the extreme case. Since even random times reach the accuracy of the grid at moderate $K$, the scheme does not rely on a precisely periodic readout. Its accuracy is set by the comb as a whole and not by the exact positions of individual lines.

\subsection{Accessible bandwidth and the admissible design window}
\label{sec:bandwidth}
\label{sec:design}

\begin{figure*}[tb]
\includegraphics[width=0.8\textwidth]{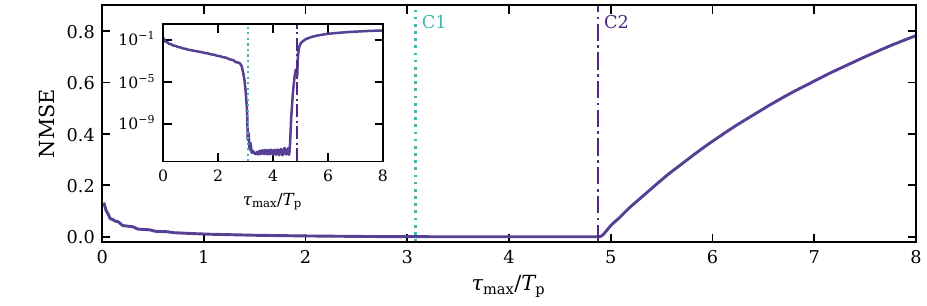}
\caption{Single qubit, NMSE against the window $\tmax/T_{\rm p}$ at fixed $K=50$, for the square wave of Eq.~(\ref{eq:squarewave}) with $T_{\rm p}=4\pi$, sampled over one full period. Dotted line, the coverage condition C1 of Eq.~(\ref{eq:c1}), at which the comb reaches the highest harmonic. Dash-dotted line, the resolution condition C2 of Eq.~(\ref{eq:c2}), at which the line spacing reaches the resolution $2\pi/L_x$ of the input interval. Inset, the same data on a logarithmic scale. Parameters in Table~\ref{tab:params}.}
\label{fig:sweep}
\end{figure*}

The window $\tmax$ determines which part of the input spectrum the readout can reach. Since each readout time $\tau_k$ contributes a line at $\omega_k=2\beta\tau_k$, Eq.~(\ref{eq:grid}), the comb extends from zero up to the line of the latest readout time, the accessible bandwidth
\begin{equation}
\label{eq:wacc1q}
\Wacc = 2\beta\,\tmax.
\end{equation}
Only $\beta$ and $\tmax$ enter this expression. The number of readout times $K$ sets how densely the lines fill the interval $[0,\Wacc]$, with the spacing $\Delta\omega=\Wacc/(K-1)$ on the uniform grid, but not where the interval ends. A harmonic of the target far above $\Wacc$ therefore cannot be represented, irrespective how large $K$ is. On the finite input interval $[0,L_x]$ this cutoff is not sharp. Two frequencies closer than the resolution $2\pi/L_x$ are hard to distinguish on this interval, so a harmonic just above $\Wacc$ is still partly represented by the highest lines of the comb. Once its distance from $\Wacc$ exceeds $2\pi/L_x$, its overlap with the comb becomes small, and its power enters the component $P^\perp y$ of Eq.~(\ref{eq:floor}).

Figure~\ref{fig:sweep} shows the consequences for the square wave of Eq.~(\ref{eq:squarewave}) with $T_{\rm p}=4\pi$, sampled over one full period. Its harmonics lie at $\omega=0.5,1.5,\dots,15.5$, and the resolution of the input interval is $2\pi/L_x=0.5$. The input scale $\beta=0.2$ and the number of readout times $K=50$ are fixed, and only the window is varied, so that a longer window both raises $\Wacc$ and widens the line spacing $\Delta\omega$. The error shows three regimes. For short windows the comb ends below the highest harmonic, and the error decreases gradually, from about $10^{-1}$ to about $10^{-3}$, as successive harmonics enter the comb (inset). At $\tmax\approx3.1\,T_{\rm p}$ the error drops abruptly, by about six orders of magnitude within a tenth of a target period, to below $10^{-10}$, where it is limited by the regularisation rather than by the span. Beyond $\tmax\approx4.9\,T_{\rm p}$ the error rises again, to about $0.8$ at $8\,T_{\rm p}$, although the comb now covers every harmonic. The two transitions follow from two conditions, which we derive next.

The drop occurs when the comb reaches the spectral reach of the target. Requiring this gives the coverage condition
\begin{equation}
\label{eq:c1}
\text{(C1)}\qquad \Wacc \ge \wmax.
\end{equation}
C1 is not a strict mathematical requirement. On a finite input interval, a harmonic above $\Wacc$ can in principle be approximated by a combination of lower frequencies, but only with large, mutually cancelling weights, which the regularisation suppresses and which would amplify any noise in the readout. We therefore regard C1 as the condition for a well-conditioned, low-weight spectral reconstruction of the target, and not as a necessary condition for approximation. It is not sufficient either, because it places the harmonic inside the comb without guaranteeing that a line falls close to it. Solved at equality, C1 gives the window that a target requires, the coverage time
\begin{equation}
\label{eq:taucov}
\tcov = \frac{\wmax}{2\beta}.
\end{equation}
For the square wave of Eq.~(\ref{eq:squarewave}) it reads $\tcov=\pi(2L-1)/(\beta T_{\rm p})$. For the parameters of Fig.~\ref{fig:sweep} this gives $\tcov\approx3.08\,T_{\rm p}$, which locates the drop of the error without any fitted parameter.

The rise at long windows is caused by the spacing of the lines. A single line represents frequencies only within about the resolution of the input interval around it. If the lines are spaced more widely than this, harmonics that fall into the gaps between them are lost, even when the comb as a whole covers them. For a grid that is not tuned to the target, a line must therefore lie within a resolution scale $\wres$ of every harmonic, which gives the resolution condition
\begin{equation}
\label{eq:c2}
\text{(C2)}\qquad \Delta\omega = 2\beta\,\Delta\tau \le \wres.
\end{equation}
For one qubit the comb contains exactly one line per readout time, and the scale is the frequency resolution of the input domain, $\wres=2\pi/L_x$. In Fig.~\ref{fig:sweep} this condition is violated beyond $\tmax=(K-1)\wres/2\beta\approx4.87\,T_{\rm p}$, where the error indeed starts to rise. The rise follows this edge and not the one computed with the harmonic spacing $\dw=1$, which would lie at $9.7\,T_{\rm p}$, and this confirms the resolution scale of a single qubit. C2 is a heuristic design guideline and not a mathematical bound. Its violation shows up as insufficient spectral coverage between the lines and as an ill-conditioned finite feature basis. For the coupled systems of Secs.~\ref{sec:two} and \ref{sec:many}, several transitions contribute at every readout time, and the line spacing that enters C2 is not known a priori. We determine it numerically in Sec.~\ref{sec:plane}.

These two conditions bound $\tmax$ from opposite sides. Coverage requires a window long enough for the comb to reach $\wmax$, whereas resolution requires it short enough for $K$ lines to fill the comb densely. Together they define the admissible window
\begin{equation}
\label{eq:window}
\frac{\wmax}{2\beta} \le \tmax \le \frac{(K-1)\,\wres}{2\beta},
\end{equation}
which is nonempty only if
\begin{equation}
\label{eq:kmin}
K \ge K_{\min} = 1 + \frac{\wmax}{\wres}.
\end{equation}

\subsection{Capacity measures of the readout matrix}
\label{sec:metrics}

\begin{figure}[tb]
\includegraphics[width=0.8\columnwidth]{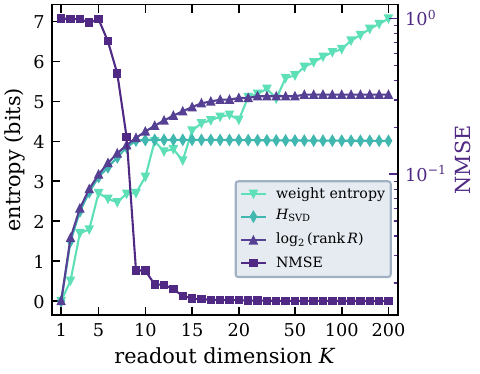}
\caption{Single qubit, capacity measures against $K$ for the square-wave target and the window of Fig.~\ref{fig:nmse_dim}, the weight entropy $H_w$, $H_{\rm SVD}$ of Eq.~(\ref{eq:svdentropy}) and $\log_2\rank R$ (left axis), together with the NMSE (right axis). $H_{\rm SVD}$ saturates at about $4$ bits at $K\approx9$, where the error stops falling, whereas $\log_2\rank R$ saturates only at $K\approx20$ and $H_w$ keeps growing. Parameters can be found in Table~\ref{tab:params}.}
\label{fig:entropy}
\end{figure}

In Fig.~\ref{fig:nmse_dim} the error stops decreasing once the readout dimension exceeds $K\approx9$, although every added readout time adds two rows to $R$. This suggests that the number of independent directions in $R$ saturates. We quantify this with three measures. The first is the singular-value entropy
\begin{equation}
\label{eq:svdentropy}
H_{\rm SVD} = -\sum_i p_i\log_2 p_i, \qquad p_i = \frac{s_i^2}{\sum_j s_j^2},
\end{equation}
where $s_i$ are the singular values of $R$. The quantity $2^{H_{\rm SVD}}$ is the effective number of independent directions. It equals the number of nonzero singular values when all of them are equal, and it is smaller when the power of $R$ is concentrated in a few directions \cite{klema_singular_1980}. The second measure is $\log_2\rank R$, the ceiling against which $H_{\rm SVD}$ is read. The third is the Shannon entropy $H_w$ of the normalised absolute weights $|w_k|/\sum_j|w_j|$, which measures how evenly the regression distributes its load over the basis \cite{feutrill_review_2021}. The first two measures depend on $R$ alone, whereas $H_w$ also depends on the target through $w$.

Figure~\ref{fig:entropy} shows the three measures together with the error, for the target and the window of Fig.~\ref{fig:nmse_dim}. At small $K$ both $H_{\rm SVD}$ and $\log_2\rank R$ grow rapidly, since each added readout time contributes a new pair of nearly independent basis functions. At $K\approx9$, $H_{\rm SVD}$ saturates at about $4$ bits, i.e., at about $16$ effective directions, and the error drops to its plateau at the same readout dimension. Beyond this point $\log_2\rank R$ continues to grow up to $K\approx20$ and then saturates at about $5$ bits, while $H_w$ keeps growing over the whole range. The sampled dynamics thus supports only a finite number of independent directions. Further rows of $R$ are nearly linear combinations of the existing ones (Sec.~\ref{sec:fourier}), and the regression spreads its load over a larger, redundant basis without gaining new spectral content. The numerical rank exceeds the effective dimension, because it also counts directions whose singular values lie many orders of magnitude below the leading ones.

The saturation can be understood from the resolution argument of Sec.~\ref{sec:bandwidth}. On an input interval of length $L_x$, frequencies closer than $2\pi/L_x$ are hard to distinguish, so the comb $[0,\Wacc]$ contains about $N_{\rm res}=1+\Wacc L_x/2\pi$ distinguishable lines, each of which contributes a cosine and a sine. For the parameters of Fig.~\ref{fig:entropy}, $\Wacc\approx7.5$ and $L_x=2\pi$, this gives $N_{\rm res}\approx8.5$ and about $17$ independent functions, in agreement with the saturation of $H_{\rm SVD}$ at $K\approx9$ and $2^{H_{\rm SVD}}\approx16$. The readout dimension at which $H_{\rm SVD}$ saturates is therefore the resolution condition C2 of Eq.~(\ref{eq:c2}), $K\ge1+2\beta\tmax/\wres$, expressed in linear-algebraic rather than spectral terms, and the saturation value of $H_{\rm SVD}$ counts the lines that the comb can resolve. The saturation of $H_{\rm SVD}$ thus identifies the effective dimension of the readout from a single evaluation of $R$, without reference to a target, and it complements the capacity measures of Refs.~\cite{dambre2012information,martinez-pena_information_2023}.

The single-qubit analysis establishes that an enriched readout of one driven qubit represents a broad class of periodic targets, and that the window and readout dimension it requires follow from the spectral reach and harmonic spacing of the target through Eqs.~(\ref{eq:window}) and (\ref{eq:kmin}). What a single qubit cannot do is move its eigenbasis with the input. The lines of its comb are placed once, by the readout times, and the input controls only the phase at which they are read. Making the basis itself input dependent requires an interaction, and therefore a second qubit.

\section{Two coupled qubits}
\label{sec:two}

An interaction allows the eigenvectors of the Hamiltonian, and not only its eigenvalues, to depend on the input. The smallest system in which this occurs is a coupled pair that we consider next.

\subsection{Hamiltonian and spectral decomposition}
\label{sec:pair_ham}
\label{sec:decomposition}

For $M=2$ we split the interaction of Eq.~(\ref{eq:hm}) into an isotropic and an anisotropic part,
\begin{equation}
\label{eq:hint}
\begin{gathered}
H_{\rm int} = J_{\rm diag}\,\Hdiag + J_{\rm off}\,\Hoff,\\
\Hdiag=\sum_{\mu}\sigma_\mu\otimes\sigma_\mu, \qquad \Hoff=\sum_{\mu\neq\nu}\sigma_\mu\otimes\sigma_\nu,
\end{gathered}
\end{equation}
where $\Hdiag$ is the Heisenberg coupling and $\Hoff$ collects the six cross-Pauli terms. To interpolate between the two with a single overall coupling strength $J$, we also use
\begin{equation}
\label{eq:alpha}
H_{\rm int} = J\left[\alpha\,\Hdiag + (1-\alpha)\,\Hoff\right], \qquad \alpha\in[0,1],
\end{equation}
which describes a pure Heisenberg coupling at $\alpha=1$ and a purely anisotropic coupling at $\alpha=0$. Unless stated otherwise, the two qubits share the input scale, $\beta^1=\beta^2=\beta$, and have different detunings, $\xi^2=6\,\xi^1$. The numerical values are listed in Table~\ref{tab:params}.

For input $x$ the Hamiltonian has an orthonormal eigenbasis $\{|\varphi_a(x)\rangle\}$ with eigenvalues $\varepsilon_a(x)$. With $c_a=\langle\varphi_a|\Psi_0\rangle$, Eq.~(\ref{eq:obs}) becomes
\begin{equation}
\label{eq:eigexp}
O_\mu^{(m)}(x,\tau) = \sum_{a,b} c_a^{*}c_b\,e^{i\varepsilon_{ab}\tau}\,\langle\varphi_a|\sigma_\mu^{(m)}|\varphi_b\rangle,
\end{equation}
where $\varepsilon_{ab}=\varepsilon_a-\varepsilon_b$ and all quantities on the right-hand side depend on $x$. Separating the diagonal terms from the pairs $a<b$ gives
\begin{align}
\label{eq:gapharm}
O_\mu^{(m)}(x,\tau) = A_0^{(m)}(x) + \sum_{a<b}\Big[&A_{ab}^{(m)}(x)\cos\varepsilon_{ab}(x)\tau \nonumber\\
+\,&B_{ab}^{(m)}(x)\sin\varepsilon_{ab}(x)\tau\Big],
\end{align}
with the baseline $A_0^{(m)}=\sum_a|c_a|^2\langle\varphi_a|\sigma_\mu^{(m)}|\varphi_a\rangle$ and the real amplitudes $A_{ab}^{(m)}$ and $B_{ab}^{(m)}$, defined as the real part and minus the imaginary part of $2\,c_a^*c_b\langle\varphi_a|\sigma_\mu^{(m)}|\varphi_b\rangle$. For $M=2$ the sum runs over the six pairs of the four eigenstates. Equation~(\ref{eq:gapharm}) has the cosine and sine structure of Eq.~(\ref{eq:comb}), now indexed by the transition frequencies instead of the bare drive. In this sense the pair generalises the single qubit.

Equation~(\ref{eq:gapharm}) also shows what an interaction can add. For two non-interacting qubits the eigenstates are products of the single-qubit eigenstates $|{\pm_x}\rangle$, which do not depend on the input. The overlaps $c_a$ and the matrix elements in Eq.~(\ref{eq:eigexp}) are then constants, and the baseline of $\sigma_y^{(m)}$ and $\sigma_z^{(m)}$ vanishes. A local operator of qubit $m$ connects only eigenstates that differ in the state of qubit $m$, so the only gap that appears is $2u^m=2(\xi^m+\beta^m x)$, which is linear in $x$. Every readout function is therefore a pure sinusoid of the input, and $\Sk$ is spanned by the two single-qubit combs with lines at $2\beta^m\tau_k$, which coincide at equal input scales. An interaction can make the eigenstates depend on the input. The baseline and the amplitudes in Eq.~(\ref{eq:gapharm}) then become functions of $x$, and the gaps $\varepsilon_{ab}(x)$ are in general nonlinear in $x$, so that the readout functions become amplitude-modulated oscillations whose local frequency varies with the input \cite{govia_nonlinear_2022,innocenti_potential_2023}. Such functions are in general not contained in the span of the two single-qubit combs. The span $\Sk$ of an interacting pair can therefore be larger than that of two non-interacting qubits read out at the same times, and the baseline, which vanishes without interaction, can itself carry information about the input.

\subsection{Dispersion of the transition frequencies}
\label{sec:dispersion2}

The accessible bandwidth of Eq.~(\ref{eq:wacc1q}) generalises directly. A term $\cos\varepsilon_{ab}(x)\tau$ oscillates in the input at the local rate $\tau\,|d\varepsilon_{ab}/dx|$, so the input frequency a readout time can contribute is set by how fast the gaps move,
\begin{equation}
\label{eq:gbound}
\omega_k = g\,\tau_k, \qquad g = \max_x\max_{a<b}\left|\frac{d\varepsilon_{ab}}{dx}\right|.
\end{equation}
 The dispersion $g$ is bounded, and the bound follows from the Hellmann-Feynman theorem. Each eigenvalue slope is the expectation value of $\partial_xH=\sum_m\beta^m\sigma_x^{(m)}$,
\begin{equation}
\label{eq:hf}
\frac{d\varepsilon_a}{dx} = \Big\langle\varphi_a\Big|\sum_m\beta^m\sigma_x^{(m)}\Big|\varphi_a\Big\rangle.
\end{equation}
The local drive operators commute, so $\sum_m\beta^m\sigma_x^{(m)}$ has eigenvalues $\sum_m\pm\beta^m$ and norm $\sum_m|\beta^m|$. Each eigenvalue slope is bounded by this norm and each gap slope, as the difference of two eigenvalue slopes, by twice it. At a common input scale,
\begin{equation}
\label{eq:wacc}
g \le 2M\beta, \qquad \Wacc = g\,\tmax \le 2M\beta\,\tmax.
\end{equation}
At $M=1$ the bound is saturated, since $\varepsilon_{ab}=2u$ gives $g=2\beta$, and Eq.~(\ref{eq:wacc}) reduces to Eq.~(\ref{eq:wacc1q}). For the pair it reads $g\le 4\beta$. With $2\beta$ replaced by $g$, the coverage condition C1 applies to coupled registers as well.

The analogy with the single qubit is, however, not complete. For one qubit every readout function is a sinusoid of the input with a fixed frequency. For coupled registers the gaps $\varepsilon_{ab}(x)$ and the amplitudes in Eq.~(\ref{eq:gapharm}) depend nonlinearly on the input, so each readout function is a superposition of chirped, amplitude-modulated components and not a finite comb of ordinary harmonics. The dispersion $g$ is the largest local phase velocity of these components, i.e., the highest local input frequency per unit evolution time. It bounds how far the local frequency content of the readout can reach, and the Duhamel estimate $|\partial_xO_\mu^{(m)}|\le2M\beta\tau$ of Appendix~\ref{app:hf} bounds the rate of variation of every readout function, envelopes included, by the same scale. Neither bound determines the full Fourier content of the readout functions, nor how densely the accessible band is filled. We therefore use $g$ only in the coverage condition, and we test the resolution of the coupled comb numerically in Sec.~\ref{sec:plane}.

Equation~(\ref{eq:wacc}) states how much bandwidth a coupled register may acquire. Whether a given interaction populates it is a separate question.

\subsection{Selection rule for spectrally active interactions}
\label{sec:selection}

At equal input scales the input enters the Hamiltonian through a single operator,
\begin{equation}
\label{eq:inputgen}
\begin{gathered}
H(x) = \beta x\,D + H_0, \qquad D=\sum_m\sigma_x^{(m)},\\
H_0 = \sum_m\xi^m\sigma_x^{(m)} + H_{\rm int}.
\end{gathered}
\end{equation}
The detuning part of $H_0$ commutes with $D$. Suppose that the interaction does as well, $[H_{\rm int},D]=0$. Then $H_0$ and $D$ have a common eigenbasis that does not depend on $x$, $H_0|\varphi_a\rangle=\varepsilon_a^0|\varphi_a\rangle$ and $D|\varphi_a\rangle=d_a|\varphi_a\rangle$. Each such vector is an eigenvector of $H(x)$ for every input, $H(x)|\varphi_a\rangle=(\varepsilon_a^0+\beta x\,d_a)|\varphi_a\rangle$, so the eigenvalues are $\varepsilon_a(x)=\varepsilon_a^0+\beta x\,d_a$, linear in $x$, and the input acts on the eigenvalues alone. A local operator $\sigma_y^{(m)}$ or $\sigma_z^{(m)}$ reverses the $x$ component of qubit $m$ and leaves the others unchanged, so it connects only eigenstates with $d_a-d_b=\pm2$. By Eq.~(\ref{eq:eigexp}) every measured readout function is then
\begin{equation}
\label{eq:dark}
O_\mu^{(m)}(x,\tau_k) = P_k\cos(2\beta\tau_kx) + Q_k\sin(2\beta\tau_kx),
\end{equation}
for $\mu\in\{y,z\}$, with coefficients $P_k$, $Q_k$ independent of $x$ (Appendix~\ref{app:selection}). This is the single-qubit comb of Eq.~(\ref{eq:grid}). A register whose interaction commutes with $D$ therefore spans no more, at the same readout times, than one qubit, and has the same accessible bandwidth $2\beta\tmax$, whatever the strength of the coupling. We call such an interaction spectrally inactive.

The Heisenberg term commutes with $D$, which is twice the total spin component $S_x$, $[\Hdiag,D]=0$, and is therefore spectrally inactive at any $J_{\rm diag}$. Increasing it moves the state of the pair far from that of the uncoupled register without changing the accessible function space. The cross-Pauli term does not commute with $D$, and along Eq.~(\ref{eq:alpha}) the commutator $(1-\alpha)J[\Hoff,D]$ vanishes only at $\alpha=1$.

\begin{figure*}[tb]
\includegraphics[width=0.92\textwidth]{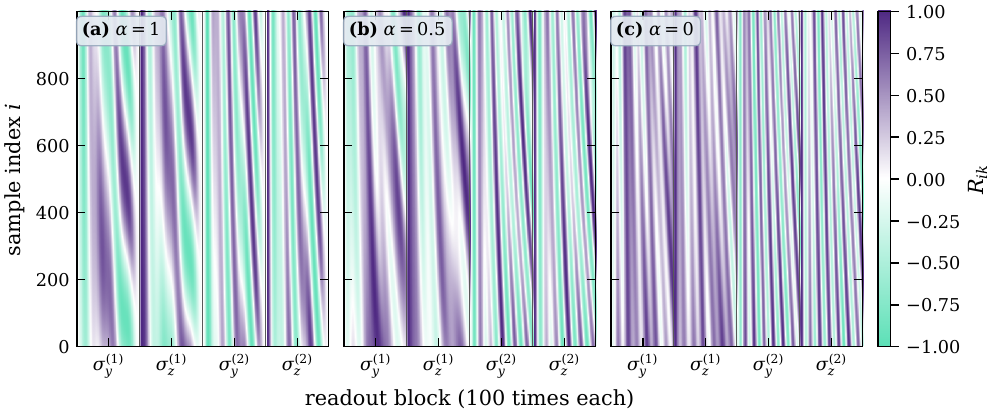}
\caption{Readout matrix $R$ of the pair at (a)~$\alpha=1$, (b)~$\alpha=0.5$ and (c)~$\alpha=0$ of Eq.~(\ref{eq:alpha}). Each panel contains one block per observable, $\sigma_y^{(1)},\sigma_z^{(1)},\sigma_y^{(2)},\sigma_z^{(2)}$, with $K=100$ readout times per block over $\tau\in[0,4]$ on the horizontal axis and the input sample index on the vertical axis. At $\alpha=1$ the interaction commutes with $D$, and every column is a sinusoid of $x$ with frequency $2\beta\tau_k$, Eq.~(\ref{eq:dark}). The stripes are curved because this frequency grows with the readout time, and they are denser in the qubit-2 blocks because of the larger detuning $\xi^2$. For $\alpha<1$ the columns are no longer pure sinusoids, and the qubit-1 blocks acquire a positive, input-dependent baseline. Parameters in Table~\ref{tab:params}.}
\label{fig:alpha}
\end{figure*}

Figure~\ref{fig:alpha} shows the readout matrix $R$ of the pair at three values of $\alpha$, at fixed coupling strength $J$. Each panel contains four blocks, one for each measured observable, $\sigma_y^{(1)}$, $\sigma_z^{(1)}$, $\sigma_y^{(2)}$ and $\sigma_z^{(2)}$. Within a block, the columns correspond to the $K=100$ readout times, increasing from left to right, and the rows to the inputs. A column therefore shows one readout function $O_\mu^{(m)}(x,\tau_k)$ along the input, and a row shows the time evolution of one observable at a fixed input.

At $\alpha=1$ the interaction is a pure Heisenberg coupling, which commutes with $D$. Equation~(\ref{eq:dark}) then requires every column to be a sinusoid of $x$ with the frequency $2\beta\tau_k$ and with an amplitude and phase that do not depend on $x$, and it excludes a constant offset. Panel (a) shows this structure. Along a column the value oscillates slowly, since $2\beta\tau_k\le1.6$ completes less than two periods on the input interval, and the stripes of equal value are curved because this frequency grows with the readout time. The stripes of the qubit-2 blocks are much denser than those of qubit 1. This density reflects the faster precession of qubit 2, whose detuning is six times larger, and it is present without any input dependence of its own. Positive and negative values are balanced in every block, as expected for a vanishing baseline.

As $\alpha$ decreases, the anisotropic term is switched on, and the pattern changes in two ways, panels (b) and (c). First, the stripes of the qubit-1 blocks become denser and less regular, and the columns are no longer sinusoids of the single frequency $2\beta\tau_k$. Second, the qubit-1 blocks shift towards positive values, most clearly at $\alpha=0$. This shift is the baseline $A_0^{(m)}(x)$ of Eq.~(\ref{eq:gapharm}), which depends on the input and vanishes at $\alpha=1$. Both changes are the signatures of an eigenbasis that rotates with the input, as discussed in Sec.~\ref{sec:pair_ham}. The anisotropic term does not commute with $D$, the amplitudes and the baseline in Eq.~(\ref{eq:gapharm}) acquire an input dependence, and the readout functions leave the single-qubit comb. The figure thus shows directly that the span of the pair extends beyond the single-qubit comb only for $\alpha<1$, in agreement with the selection rule.

\subsection{The coupling plane at matched budget}
\label{sec:plane}

\begin{figure}[tb]
\includegraphics[width=\columnwidth]{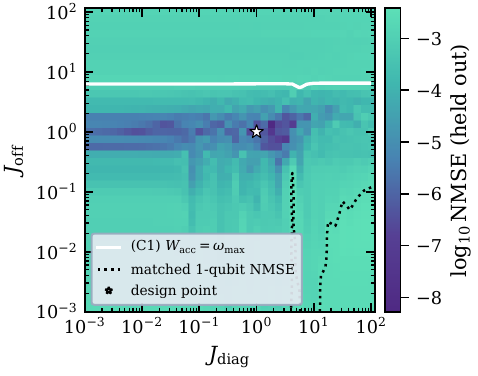}
\caption{Pair, held-out $\log_{10}\nmse$ over the plane of isotropic and anisotropic coupling at $F=120$ ($K=30$), $\beta=0.4$, $\tau\in[0,16]$, for one full period of the target. Solid contour, the coverage condition C1, $\Wacc=\wmax$, evaluated from the dispersion and not fitted to the surface. Dotted contour, the error of the matched single qubit. Star, the design point $J_{\rm diag}=J_{\rm off}=1$. The empirical resolution condition of Sec.~\ref{sec:plane}, $2\beta\Delta\tau\le2\pi/L_x$, does not depend on the coupling and is satisfied on the whole plane, so it has no contour.}
\label{fig:plane}
\end{figure}

Figure~\ref{fig:plane} shows the error of the pair over five decades of orders of magnitude in $J_{\rm diag}$ and $J_{\rm off}$, at $F=120$ ($K=30$), on the window $\tau\in[0,16]$ and for one full period of the target. With the measured dispersion $g\approx1.55$ of the pair, the window lies above the coverage time of the pair, $\wmax/g\approx10$. Whether $K=30$ readout times also resolve the comb is examined below. The solid contour marks the coverage condition C1, and the dotted contour the error of the matched single qubit, $K=60$ on the same window. The error varies by about six orders of magnitude across the plane, and the variation runs almost entirely along $J_{\rm off}$. The lowest errors, around $10^{-8}$, form a horizontal band at $J_{\rm off}\approx0.5$ to $2$ that extends over nearly the whole range of $J_{\rm diag}$. Towards smaller and larger $J_{\rm off}$ the error rises, and above the C1 contour it reaches about $10^{-3}$. At fixed $J_{\rm off}$ the error changes much less with $J_{\rm diag}$. At the design point $J_{\rm diag}=J_{\rm off}=1$ the pair improves on the matched single qubit by about four orders of magnitude, and it lies below the single-qubit level over more than $90\%$ of the plane.

This asymmetry is the one predicted by the selection rule. The Heisenberg coupling commutes with $D$ and adds no lines, whatever its strength, whereas the anisotropic coupling rotates the eigenbasis with the input and enlarges the span (Fig.~\ref{fig:alpha}). The accuracy of the pair is therefore controlled by $J_{\rm off}$ and not by $J_{\rm diag}$.

\begin{figure*}[tb]
\includegraphics[width=0.9\textwidth]{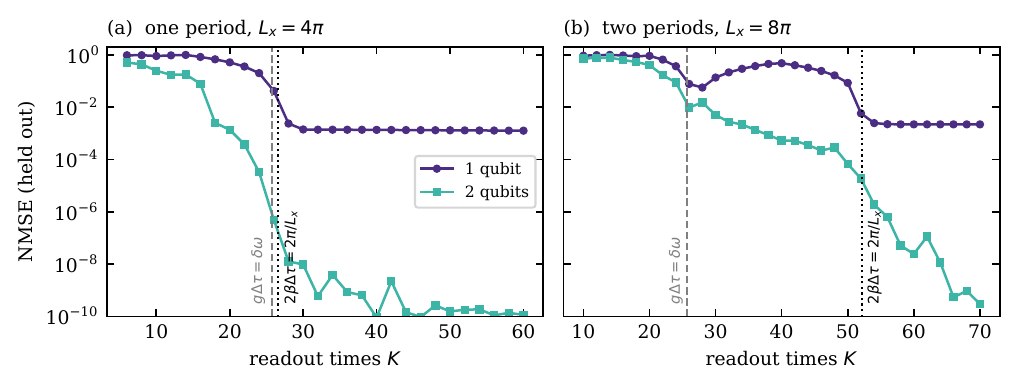}
\caption{Resolution of the coupled comb. Held-out NMSE against the number of readout times $K$ at fixed window $\tmax=16$, for one qubit and for the pair at the design point $J_{\rm diag}=J_{\rm off}=1$. Target, the square wave of Eq.~(\ref{eq:squarewave}) with $T_{\rm p}=4\pi$ over (a)~one period, $L_x=4\pi$, and (b)~two periods, $L_x=8\pi$. Dotted lines, the single-qubit resolution condition $2\beta\Delta\tau=2\pi/L_x$. Dashed lines, the condition $g\Delta\tau=\dw$ with the dispersion $g\approx1.55$ of the pair. Parameters in Table~\ref{tab:params}.}
\label{fig:pairres}
\end{figure*}

The operating point of Fig.~\ref{fig:plane} also tests the resolution condition for coupled registers. Applied naively, with the dispersion $g$ in place of $2\beta$ and with the resolution $2\pi/L_x=0.5$ of the input interval, C2 would require $K\ge1+g\tmax L_x/2\pi\approx51$, and the pair at $K=30$ would lie outside its admissible window. Figure~\ref{fig:pairres} shows that this is not the case. It compares the held-out error of the pair at the design point with that of a single qubit, as a function of $K$ at the fixed window $\tmax=16$. For one period of the target, panel (a), the errors of both reservoirs collapse near $K\approx27$. To identify the relevant line spacing, we repeat the scan for two periods of the same target, $L_x=8\pi$, panel (b). This halves the resolution $2\pi/L_x$ of the input interval but leaves the harmonic spacing $\dw$ unchanged. The collapse of both reservoirs now moves to $K\approx52$. In both cases its position agrees with the single-qubit condition $2\beta\Delta\tau\le2\pi/L_x$. It disagrees with the naive condition $g\Delta\tau\le2\pi/L_x$, which predicts $K\approx51$ and $100$, and with the condition $g\Delta\tau\le\dw$, which predicts $K\approx26$ in both panels, where the error of the pair in panel (b) is still about $10^{-2}$. Below the threshold the error of the pair decreases gradually rather than abruptly, which indicates that the additional transitions partly fill the gaps between the lines.

For the coupled pair, the dispersion $g$ thus sets the reach of the comb, whereas its resolution is set by the bare line spacing $2\beta\Delta\tau$, as for one qubit. We use this empirical resolution condition, $2\beta\Delta\tau\le2\pi/L_x$, for the coupled registers below. It is supported by Fig.~\ref{fig:pairres} but not derived, and it may change for other couplings or larger registers. With it, the operating point of Fig.~\ref{fig:plane} lies inside the admissible window, $\wmax/g\approx10\le\tmax=16\le(K-1)\pi/(\beta L_x)\approx18$.

\section{Extension to \texorpdfstring{$M$}{M} coupled qubits}
\label{sec:many}
\label{sec:dispersion}
\label{sec:coverage}

Every relation of Sec.~\ref{sec:two} was written for general $M$. The derivation of the dispersion bound, Eq.~(\ref{eq:wacc}), does not depend on $M$. The local drives commute for any register, $\sum_m\beta^m\sigma_x^{(m)}$ has the norm $M\beta$ at a common input scale, and each gap slope is bounded by twice this norm. The bound $g\le2M\beta$ therefore holds for every $M$, with equality at $M=1$, and it is the only route through which the register size enters the accessible bandwidth. Solving the coverage condition C1 at equality with the general dispersion gives the coverage time
\begin{equation}
\label{eq:taucovM}
\tcov(M) = \frac{\wmax}{g} \ge \frac{\wmax}{2M\beta}.
\end{equation}
Since the dispersion of a coupled register lies below the ceiling, Eq.~(\ref{eq:taucovM}) is a bound and not an equality. It is a conditional lower bound on the spectral-coverage time, valid under the coverage criterion C1, and not a computational speed limit. In particular, it does not imply that a quantum reservoir needs at least this evolution time to approximate an arbitrary target to a prescribed error. An added qubit can thus shorten the evolution window that a target requires, at best in proportion to $1/M$, rather than lower the error floor once the window is long enough. For the pair this is already visible in Sec.~\ref{sec:plane}. The window $\tmax=16$ used there lies above the coverage time of the pair, $\wmax/g\approx10$, but below that of one qubit, $\wmax/2\beta\approx19$, which is the origin of the advantage of the pair in Fig.~\ref{fig:plane}. At fixed budget $F=2MK$ the benefit is also bounded. With the empirical resolution condition of Sec.~\ref{sec:plane}, the admissible window of an $M$-qubit register is $\wmax/g\le\tmax\le(K-1)\wres/2\beta$, with $K=F/2M$ and $\wres=2\pi/L_x$. It is nonempty only if $K-1\ge2\beta\wmax/(g\wres)$. Since $g\le2M\beta$, this requires
\begin{equation}
\label{eq:Mmax}
M \le M_{\max} = \frac{F}{2}-\frac{\wmax}{\wres}.
\end{equation}
This is a heuristic upper limit on the useful register size under the adopted resolution model, not a theorem. For the square wave at $F=120$ it gives $M_{\max}\approx29$, far beyond the registers studied here, so at this budget the number of readout times does not restrict them.

\subsection{Growth of the accessible feature space}
\label{sec:scaling}

Beyond the dispersion, an added qubit enlarges the set of frequencies present at every readout time. A register of $M$ qubits has $2^M$ levels and at most
\begin{equation}
\label{eq:gapcount}
\binom{2^M}{2} = 2^{M-1}\left(2^M-1\right)
\end{equation}
distinct transition gaps in Eq.~(\ref{eq:gapharm}), against a single line per readout time for an uncoupled register at equal input scales. Which of these lines reach the local readout is decided by the selection rule of Sec.~\ref{sec:selection}.

\begin{figure}[tb]
\includegraphics[width=0.8\columnwidth]{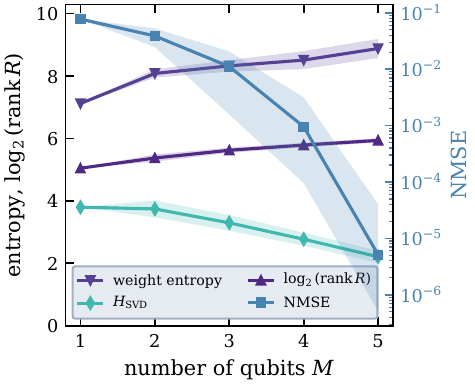}
\caption{All-to-all register of $M$ qubits with random couplings, averaged over $100$ realisations (bands, one standard deviation). Weight entropy, $H_{\rm SVD}$ and $\log_2\rank R$ (left axis) and in-sample NMSE (right axis) against $M$, at the same $K$ readout times per qubit for every $M$. Target, half a period of a square wave of period $2\pi$. Parameters in Table~\ref{tab:params}.}
\label{fig:scaling}
\end{figure}

To examine larger registers, we consider an all-to-all coupled register in which every qubit receives the input at the scale $\beta$ of Sec.~\ref{sec:two}. The detunings $\xi^m$ are drawn uniformly from $[0.1,5]$, and the couplings $J^{\rm diag}_{ij}$ and $J^{\rm off}_{ij}$ uniformly from $[0.1,3]$. The couplings are drawn once for five qubits and restricted to the first $M$, so that every register contains the smaller ones as subsystems, and all results are averaged over $100$ realisations. Every register is read at the same $K$ readout times per qubit over the same window, and the target is half a period of a square wave of period $2\pi$ (Table~\ref{tab:params}).

Figure~\ref{fig:scaling} shows the error and the capacity measures of Sec.~\ref{sec:metrics} for $M=1$ to $5$. The in-sample error falls by about four orders of magnitude, and the gain grows with the register size. The first added qubit lowers the error only by approximately a factor of five, the last one by more than two orders of magnitude. The coverage condition accounts for this behaviour. The spectral reach of this target is $2\wmax$, while by Eq.~(\ref{eq:wacc}) the accessible bandwidth at fixed window grows at most as $2M\beta\tmax$. At the window used here, the comb can reach the highest harmonic of the target only for $M\ge3$. For smaller registers the error is dominated by the harmonics outside the comb, whereas from $M=3$ on they enter the comb, and every further qubit lowers the error by an order of magnitude or more. This is the coverage mechanism of Eq.~(\ref{eq:taucovM}) seen at fixed window instead of fixed $M$.

The capacity measures show that the gain does not come from the length of the readout vector. The number of measured values $F=2MK$ grows with $M$, since $K$ is fixed per qubit, but $\log_2\rank R$ rises only from about $5$ to $6$, i.e., from about $30$ to about $60$ independent directions. This is far below both $F$ and the number of inputs $N$, so most of the added rows are linear combinations of the others, and the in-sample error is not lowered by an interpolation of the training data. $H_{\rm SVD}$ decreases with $M$, from about $3.8$ to $2.2$ bits, and moves away from $\log_2\rank R$. If the modes added by each qubit were mutually incoherent, they would populate the singular spectrum evenly and drive $H_{\rm SVD}$ towards this ceiling. That it moves away from the ceiling indicates that interference among the added transitions concentrates the response of the register in a few dominant directions. The improvement with $M$ is thus carried by the enlarged spectral reach of the comb, in agreement with the budget-matched, held-out results of Sec.~\ref{sec:two}. Since every quantity for $M>1$ is an average over random couplings, it describes a typical all-to-all register rather than an engineered topology.

\section{Discussion}
\label{sec:discussion}

We have analysed a readout enrichment for quantum reservoir computing in which additional capacity is generated not by adding qubits or drives, but by sampling one coherent evolution at many times. The central analytical result is that, for a driven qubit, this readout is exactly a truncated trigonometric series in the input, Eq.~(\ref{eq:comb}). The attainable accuracy, the shape of the learned weights and the failure modes of the regression then follow from the properties of finite, nonorthogonal Fourier bases. Because the readout functions are known, the projection argument of Eq.~(\ref{eq:floor}) turns each design choice into a quantity that can be evaluated in advance. Table~\ref{tab:summary} collects the resulting relations together with their status and the place where each is tested.

\begin{table*}[tb]
\caption{Design relations of temporally multiplexed Hamiltonian reservoirs. The column Hypotheses lists the conditions under which a relation holds, and the column Test the figure or section in which it is checked. \emph{Exact} means proved under the stated hypotheses, \emph{bound} a proved inequality, \emph{criterion} a condition derived for untuned uniform grids, \emph{heuristic} a design guideline that is neither necessary nor sufficient, and \emph{estimate} a counting argument.}
\label{tab:summary}

\begin{ruledtabular}
\footnotesize
\begin{tabular}{@{}p{2.2cm}p{3.6cm}p{3.3cm}p{1.9cm}p{0.8cm}p{2.3cm}@{}}
\raggedright Quantity & \raggedright Relation & \raggedright Hypotheses & \raggedright Status & \raggedright Eq. & \raggedright Test \tabularnewline
\hline
\raggedright line position & \raggedright $\omega_k=g\tau_k$, $g=2\beta$ for $M=1$ & \raggedright one qubit & \raggedright exact & \raggedright (\ref{eq:grid}) & \raggedright Figs.~\ref{fig:sinusoid}, \ref{fig:nmse_dim} \tabularnewline
\raggedright detuning & \raggedright accuracy independent of $\xi$ & \raggedright both quadratures measured & \raggedright exact & \raggedright (\ref{eq:xirot}) & \raggedright App.~\ref{app:xi} \tabularnewline
\raggedright coverage, C1 & \raggedright $g\tmax\ge\wmax$ & \raggedright low-weight, regularised fit & \raggedright criterion & \raggedright (\ref{eq:c1}) & \raggedright Figs.~\ref{fig:nmse_dim}, \ref{fig:sweep} \tabularnewline
\raggedright resolution, C2 & \raggedright $2\beta\Delta\tau\le2\pi/L_x$ & \raggedright untuned uniform grid, empirical for $M=2$ & \raggedright heuristic & \raggedright (\ref{eq:c2}) & \raggedright Figs.~\ref{fig:nmse_dim}, \ref{fig:sweep}, \ref{fig:pairres} \tabularnewline
\raggedright readout dimension & \raggedright $K\ge1+\wmax/\wres$ & \raggedright C1 and C2 & \raggedright heuristic & \raggedright (\ref{eq:kmin}) & \raggedright Fig.~\ref{fig:sweep} \tabularnewline
\raggedright effective dimension & \raggedright $2^{H_{\rm SVD}}\approx2(1+\Wacc L_x/2\pi)$ & \raggedright one qubit & \raggedright estimate & \raggedright (\ref{eq:svdentropy}) & \raggedright Fig.~\ref{fig:entropy} \tabularnewline
\raggedright dispersion & \raggedright $g\le 2M\beta$ & \raggedright common input scale & \raggedright bound & \raggedright (\ref{eq:wacc}) & \raggedright Sec.~\ref{sec:many} \tabularnewline
\raggedright selection rule & \raggedright $[H_{\rm int},D]=0\Rightarrow$ single-qubit comb & \raggedright equal input scales, local readout & \raggedright exact & \raggedright (\ref{eq:dark}) & \raggedright Figs.~\ref{fig:alpha}, \ref{fig:plane} \tabularnewline
\raggedright coverage time & \raggedright $\tcov(M)\ge\wmax/2M\beta$ & \raggedright as for $g$, under C1 & \raggedright conditional bound & \raggedright (\ref{eq:taucovM}) & \raggedright Figs.~\ref{fig:plane}, \ref{fig:scaling} \tabularnewline
\raggedright register size & \raggedright $M\le F/2-\wmax/\wres$ & \raggedright fixed budget $F$ & \raggedright heuristic & \raggedright (\ref{eq:Mmax}) & \raggedright not tested \tabularnewline
\end{tabular}
\end{ruledtabular}
\end{table*}

These results do not establish a quantum advantage, and they do not rely on one. They show that temporal multiplexing in Hamiltonian reservoirs admits a spectral design theory. The quantum system supplies a physically generated feature basis whose usefulness is governed by the quantities that characterise any instrument of this kind, namely bandwidth, resolution and selection rules. The appropriate comparison is therefore with classical feature maps, since a deterministic comb with the same number of lines over the same interval spans a comparable subspace. What the relations determine is where the lines of the instrument fall and which of them the dynamics populates.

Two of the relations are specific to the quantum setting. The dispersion ceiling of Eq.~(\ref{eq:wacc}) is a statement about the eigenvalues of a coupled register, and the selection rule of Sec.~\ref{sec:selection} is a statement about operator symmetry. The remaining relations are independent of the architecture. Sampling any input-dependent evolution constructs a spectral basis in the input, in which the window sets the bandwidth, the number of samples sets the resolution, and the spectral support of the target determines what is required of each. The effective dimension of this basis, measured by the singular-value entropy of the readout matrix, saturates where the resolution condition is met, so it can be read from the readout matrix alone, without a target. The same framework also grades targets. The difficulty of a target is its spectral reach relative to that of the reservoir, the criterion used in bandwidth-limited spectral estimation \cite{mccaul2025snacks}.

For coupled systems the selection rule identifies anisotropic rather than isotropic couplings as the source of the enlarged function space. In the pair, the anisotropic coupling lowers the error by about four orders of magnitude relative to a single qubit at the same readout budget, whereas the Heisenberg coupling has little effect at any strength. An added qubit is beneficial, and Eq.~(\ref{eq:taucovM}) locates the benefit. At fixed budget it shortens the evolution window that a target requires, at best in proportion to $1/M$ and up to the register size of Eq.~(\ref{eq:Mmax}), rather than lowering the error floor.

The limitations of the analysis should be read together with its claims. The encoding is memoryless throughout, so delay embedding and the temporal tasks it addresses lie outside the present scope. The relations are derived for arbitrary $M$ but tested only for registers of up to five qubits, and in the five-qubit study the number of readout times per qubit, not the number of measured values, is held fixed. Equation~(\ref{eq:taucovM}) is a lower bound on the required window, and its extrapolation to larger registers is where the theory is most exposed. The expectation values are treated as exact. With a finite number $N_{\rm s}$ of runs per expectation value (Sec.~\ref{sec:readout_def}) each feature carries a statistical error of order $1/\sqrt{N_{\rm s}}$, which the large, alternating weights of an ill-conditioned readout (Sec.~\ref{sec:conditioning}) amplify. The regularisation then acts as a noise filter, and the capacity measures of Sec.~\ref{sec:metrics} acquire a noise-dependent meaning \cite{hu_tackling_2023}. Decoherence limits the usable window, so the coverage time of Eq.~(\ref{eq:taucovM}) must be compared with the coherence time of the register, and the $1/M$ shortening then becomes a direct hardware resource. Finally, C1 and C2 are heuristic design criteria rather than mathematical bounds. They neither guarantee a small error nor single out an optimal reservoir among those that satisfy them, and for coupled registers the resolution condition is an empirical rule established for the pair, Fig.~\ref{fig:pairres}.

The construction requires only a family of Hamiltonians indexed by the input and the repeated readout of local observables, which superconducting, trapped-ion, neutral-atom and solid-state spin registers all provide. Since the mechanism relies only on oscillatory expectation values and a linear readout, we expect the design relations to transfer to other quantum reservoir schemes. In each of them, the function space accessible to the reservoir can be determined from its generator before any weight is fitted.

\begin{acknowledgments}
This research was supported by the National Research, Development, and Innovation Office of Hungary within grant FK 145395. We acknowledge the support of the European Union under Horizon Europe for the QRC-4-ESP project (Grant Agreement 101129663) and the QUEST project (Grant Agreement 101156088). The computations were enabled by resources provided by the National Academic Infrastructure for Supercomputing in Sweden (NAISS) and the Swedish National Infrastructure for Computing (SNIC) at NSC, partially funded by the Swedish Research Council through grant agreements no.~2022-06725 and no.~2018-05973. We acknowledge EuroHPC JU for awarding the project ID EHPC-REG-2025R01-174 access to the EuroHPC supercomputer LUMI, hosted by CSC (Finland) and the LUMI consortium through a EuroHPC Regular Access call.
\end{acknowledgments}

\section*{Data and code availability}
The data and code that support the findings of this article are available from the authors upon reasonable request.

\appendix
\section{Proofs}
\label{app:proofs}

\subsection{Invariance under the detuning}
\label{app:xi}
For a single qubit, the detuning does not affect the attainable accuracy of the combined readout. Substituting $u=\xi+\beta x$ into Eq.~(\ref{eq:oyoz}) gives
\begin{equation}
\label{eq:phase}
\begin{aligned}
O_z(x,\tau_k) &= \cos(2\beta\tau_k x + 2\xi\tau_k),\\
O_y(x,\tau_k) &= -\sin(2\beta\tau_k x + 2\xi\tau_k),
\end{aligned}
\end{equation}
so $\xi$ enters only through the input-independent phase $2\xi\tau_k$. Within the pair of rows belonging to $\tau_k$, this phase acts as a rotation,
\begin{equation}
\label{eq:xirot}
\begin{gathered}
R_\xi = Q(\xi)\,R_0, \qquad Q^TQ=I,\\
Q(\xi)=\bigoplus_{k}\begin{pmatrix}\cos 2\xi\tau_k & \sin 2\xi\tau_k\\ -\sin 2\xi\tau_k & \cos 2\xi\tau_k\end{pmatrix},
\end{gathered}
\end{equation}
where $R_0$ is the readout matrix at $\xi=0$. An orthogonal transformation of the rows leaves the ridge output unchanged. For $R'=QR$ with $Q$ orthogonal,
\begin{equation}
\begin{aligned}
\bar y' &= yR'^T(R'R'^T+\lambda I)^{-1}R'\\
&= yR^TQ^T\,Q(RR^T+\lambda I)^{-1}Q^T\,QR = \bar y,
\end{aligned}
\end{equation}
where $(QAQ^T+\lambda I)^{-1}=Q(A+\lambda I)^{-1}Q^T$ was used. The row space $\Sk$ is unchanged as well, so the error floor of Eq.~(\ref{eq:floor}) is invariant. An unpenalised constant term does not change the argument, because centring acts on the sample index and $Q$ on the feature index. The NMSE of the combined readout is therefore exactly independent of $\xi$, for every $\lambda$, and the detuning only sets a baseline precession rate. The statement requires both quadratures at every $\tau_k$. For a single-quadrature readout, the rotation mixes the measured row with an unmeasured one, and the accuracy does depend on $\xi$. We confirmed the invariance numerically for the square wave and the parameters of Fig.~\ref{fig:sweep} at $\tmax=6\,T_{\rm p}$. Over $\xi\in[-10,10]$, the relative deviation of the NMSE from its mean varies by less than $2\times10^{-15}$, the precision of the arithmetic, when the readout is evaluated with the closed form of Eq.~(\ref{eq:oyoz}).

\subsection{Dispersion and derivative bounds}
\label{app:hf}

Let $V=\partial_xH=\sum_m\beta^m\sigma_x^{(m)}$. The operators $\sigma_x^{(m)}$ commute and have the common eigenvectors $|\pm\rangle^{\otimes M}$, so $\lVert V\rVert=\sum_m|\beta^m|$. For the sorted eigenvalues of $H(x)$, Weyl's inequality \cite{bhatia_matrix_1997} gives $|\varepsilon_a(x')-\varepsilon_a(x)|\le\lVert H(x')-H(x)\rVert=|x'-x|\,\lVert V\rVert$. Every eigenvalue is therefore Lipschitz with constant $\lVert V\rVert$ and every gap with $2\lVert V\rVert$, whether or not the eigenvalues are degenerate; where they are differentiable the slope is Eq.~(\ref{eq:hf}). At a common scale $\lVert V\rVert=M\beta$, which proves Eq.~(\ref{eq:wacc}).
For the readout functions, Duhamel's formula
\begin{equation}
\partial_x e^{-iH\tau} = -i\int_0^\tau e^{-iH(\tau-s)}\,V\,e^{-iHs}\,ds
\end{equation}
gives $\lVert\partial_xe^{-iH\tau}\rVert\le\tau\lVert V\rVert$. Differentiating Eq.~(\ref{eq:obs}) produces two such terms, and with $\lVert\sigma_\mu^{(m)}\rVert=1$ one obtains $|\partial_xO_\mu^{(m)}|\le2\tau\lVert V\rVert=2M\beta\tau$.

\subsection{Selection rule}
\label{app:selection}
Let $[H_0,D]=0$ in Eq.~(\ref{eq:inputgen}). Choose a common eigenbasis $\{|\varphi_a\rangle\}$ of $H_0$ and $D$, with $H_0|\varphi_a\rangle=\varepsilon_a^0|\varphi_a\rangle$ and $D|\varphi_a\rangle=d_a|\varphi_a\rangle$, $d_a\in\{-M,-M+2,\dots,M\}$. It diagonalises $H(x)$ for every $x$, with $\varepsilon_a(x)=\varepsilon_a^0+\beta xd_a$, and the overlaps $c_a$ do not depend on $x$. For $\mu\in\{y,z\}$ the operator $\sigma_\mu^{(m)}$ anticommutes with $\sigma_x^{(m)}$ and commutes with $\sigma_x^{(m')}$, $m'\neq m$, hence $\sigma_\mu^{(m)}D=(D-2\sigma_x^{(m)})\sigma_\mu^{(m)}$ and $\sigma_\mu^{(m)}$ maps each eigenspace of $D$ with eigenvalue $d$ into the eigenspaces $d\pm2$. The matrix elements in Eq.~(\ref{eq:eigexp}) therefore vanish unless $d_a-d_b=\pm2$, and
\begin{equation}
O_\mu^{(m)}(x,\tau) = \sum_{d_a-d_b=\pm2} c_a^*c_b\,e^{i\varepsilon_{ab}^0\tau}\,e^{\pm2i\beta\tau x}\,\langle\varphi_a|\sigma_\mu^{(m)}|\varphi_b\rangle,
\end{equation}
a real combination of $\cos2\beta\tau x$ and $\sin2\beta\tau x$ with $x$ independent coefficients, which is Eq.~(\ref{eq:dark}). For $\sigma_x^{(m)}$ only $d_a=d_b$ contributes and the readout is independent of $x$.

\section{Numerical conventions}
\label{app:numerics}

\begin{table*}[t]
\caption{Parameters of every figure. HP denotes half a period of the square wave, FP a full period, and ``int.'' an unpenalised constant in the regression. The single-qubit figures use the closed form of Eq.~(\ref{eq:oyoz}) and, apart from Fig.~\ref{fig:sinusoid}, no constant term. The two-qubit figures use $J_{\rm diag}=J_{\rm off}=1$ unless the coupling is varied.}
\label{tab:params}
\footnotesize\setlength{\tabcolsep}{2pt}
\begin{ruledtabular}
\begin{tabular}{llllllll}
Fig. & $M$ & $\xi$ & $\beta$ & $K$ & $\tmax$ & target, $N$ & $\lambda$ \\
\hline
\ref{fig:sinusoid} & 1 & 0 & 1 & 100 & $30\pi$ & one period, 101 & $10^{-3}$, int. \\
\ref{fig:nmse_dim} & 1 & 1 & 0.2 & 1 to 100 & $6\pi$ & FP of $2\pi$, 2000 & $10^{-3}$ \\
\ref{fig:sampling} & 1 & 1 & 0.2 & 1 to 200 & $6\pi$ & FP of $4\pi$, 2000 & $10^{-3}$ \\
\ref{fig:sweep} & 1 & 1 & 0.2 & 50 & swept & FP of $4\pi$, 2000 & $10^{-6}$ \\
\ref{fig:entropy} & 1 & 1 & 0.2 & 1 to 200 & $6\pi$ & FP of $2\pi$, 2000 & $10^{-6}$ \\
\ref{fig:alpha} & 2 & 0.5, 3 & 0.2 & 100 & 4 & HP of $4\pi$, 1000 & no fit \\
\ref{fig:plane} & 2 & 0.5, 3 & 0.4 & 30 & 16 & FP of $4\pi$, 400 & $10^{-6}$ \\
\ref{fig:scaling} & 1 to 5 & random & 0.4 & 100 & 16 & HP of $2\pi$, 1000 & $10^{-6}$, int. \\

\ref{fig:pairres} & 1, 2 & 0.5, 3 & 0.4 & 6 to 70 & 16 & 1 and 2 FP of $4\pi$, 400 per period & $10^{-6}$ \\
\end{tabular}
\end{ruledtabular}
\end{table*}

All quantities are dimensionless with $\hbar=1$. Readout times are $K$ equally spaced points on $[0,\tmax]$ including both ends, so that $\Delta\tau=\tmax/(K-1)$, unless a random scheme is stated. For one qubit the readout matrix follows from Eq.~(\ref{eq:oyoz}) or, equivalently, from direct propagation. For coupled systems it is obtained by exact diagonalisation of Eq.~(\ref{eq:hm}) followed by Eq.~(\ref{eq:eigexp}), or by direct propagation. Where a constant term is included in the regression it is not penalised. Where results are averaged over random couplings or random readout times, the average runs over $100$ independent realisations and a band spans one standard deviation. Unless stated otherwise, registers of different size are compared at fixed $F=2MK$.

Table~\ref{tab:params} lists the parameters of every figure. The captions of the figures refer to this table instead of repeating the values.

\bibliography{literature}

\end{document}